\documentclass[conference]{IEEEtran}

\usepackage{cite}
\usepackage{amsmath,amssymb,amsfonts}
\usepackage{algorithmic}
\usepackage{graphicx}
\usepackage{textcomp}
\usepackage{xcolor}
\usepackage{bm}
\usepackage{multirow}
\usepackage{booktabs}
\usepackage{url}
\usepackage{balance}

\newcommand{\C}{\mathbb{C}}

\newcommand{\vect}[1]{\bm{#1}}
\newcommand{\mat}[1]{\bm{#1}}

\newcommand{\herm}{^{\mathrm{H}}}
\newcommand{\trans}{^{\mathrm{T}}}

\def\BibTeX{{\rm B\kern-.05em{\sc i\kern-.025em b}\kern-.08em
    T\kern-.1667em\lower.7ex\hbox{E}\kern-.125emX}}

\usepackage{eso-pic}
\begin{document}
\AddToShipoutPicture*{\put(45,22){\parbox{\dimexpr\paperwidth-90pt\relax}{\scriptsize\centering
\copyright~2026 IEEE. Personal use of this material is permitted. Permission from IEEE must be obtained for all other uses, in any current or future media, including reprinting/republishing this material for advertising or promotional purposes, creating new collective works, for resale or redistribution to servers or lists, or reuse of any copyrighted component of this work in other works.}}}

\title{On Multi-Band Fusion Strategies for Extended Target Sensing in ISAC}

\author{
\IEEEauthorblockN{Lorenzo Bezzetto\textsuperscript{1,2}, Mario H. Casta\~{n}eda Garcia\textsuperscript{1}, Richard A. Stirling-Gallacher\textsuperscript{1}, and Giuseppe Caire\textsuperscript{2}}
\IEEEauthorblockA{\textsuperscript{1}Advanced Wireless Technology Laboratory, Heisenberg Research Center\\Huawei Technologies Duesseldorf GmbH, Munich, Germany}
\IEEEauthorblockA{\textsuperscript{2}Faculty of Electrical Engineering and Computer Science, Technical University of Berlin, Berlin, Germany}
}

\maketitle

\begin{abstract}
Multi-band sensing is a promising approach for integrated sensing and communication (ISAC) systems, as it leverages frequency diversity to improve target reconstruction. However, prior work mainly considers single-point targets with identical interaction points across bands, whereas extended targets—such as vehicles—exhibit frequency-dependent scattering that complicates multi-band fusion. In this paper, we investigate multi-band fusion strategies for extended target sensing in a bistatic MIMO-OFDM ISAC system. We consider a channel model where interaction points on an extended target may differ across frequency bands, using three ground truth models with different levels of cross-band channel consistency. Our sensing procedure combines angular estimation, digital beamforming, and spectral analysis. Two fusion strategies are analyzed: \emph{data association}, which pairs estimated points across bands and refines their parameter estimates, and \emph{feature-level fusion}, which merges the per-band estimated point clouds without pairing. Through simulations based on ray-tracing-generated channels, we show that the optimal strategy depends on the target type: data association yields higher accuracy for point-like targets, while feature-level fusion provides a diversity gain in point cloud completeness for extended targets.
\end{abstract}


\section{Introduction}
\label{sec:intro}

Integrated sensing and communication (ISAC) is a key technology for sixth-generation (6G) wireless systems, enabling the dual use of spectrum and hardware for both communication and sensing~\cite{liu2022isac}. Among ISAC configurations, bistatic setups with spatially separated transmitter and receiver are attractive for vehicular and environmental reconstruction scenarios, as they can reuse existing base stations for sensing~\cite{pucci2022performance}.

A key challenge is the sensing of \emph{extended targets}, i.e., objects such as vehicles or buildings that span multiple resolution cells and generate multiple interaction points (scattering centers) on their surface~\cite{du2023isac}. Unlike single-point targets, extended targets create closely spaced multipath components that carry useful object information but are hard to resolve individually, making accurate point cloud reconstruction more challenging.%

Multi-band sensing, i.e., sensing based on measurements over multiple frequency sub-bands, has been identified as a promising approach to improve sensing performance~\cite{gonzalez2025six}. The additional frequency diversity can provide finer range resolution and capture complementary features of the target at different frequencies. Prior works on multi-band sensing have explored both intra-band~\cite{wei2022robust} and inter-band~\cite{liu2025ca} configurations. However, a common assumption in the existing literature is that the interaction points on the target are identical across all frequency bands and that the channel coefficients are either the same or known \emph{a priori}. In practice, this assumption may not always hold. Different frequency bands interact differently with the same physical object due to frequency-dependent scattering phenomena~\cite{pegoraro2025fr3}, and the set of visible interaction points may vary between bands. This has important implications in the design of multi-band fusion algorithms: pairing estimated interaction points across bands (data association) requires care, as matched points may originate from different physical scatterers, causing erroneous fusion.

In this paper, we address this challenge by investigating non-coherent multi-band fusion strategies for extended target sensing considering different ground truth models. The main contributions are as follows:
\begin{itemize}
    \item We formulate a bistatic MIMO-OFDM multi-band ISAC system model that accounts for frequency-dependent interaction points and channel coefficients, with three ground truth models (GT1--GT3) capturing different potential levels of cross-band consistency.
    \item Based on a per-band sensing procedure comprising 2D-MUSIC for AoA estimation, Capon beamforming for per-path signal isolation, and 1D-MUSIC for range and Doppler estimation, we propose and compare two multi-band fusion strategies: i)~\emph{data association with non-coherent fusion}, which pairs points across bands via a distance-based threshold and refines their estimated positions, and ii)~\emph{feature-level fusion}, which directly merges the per-band estimated point clouds.
    \item Through ray-tracing simulations we show that data association works best for well-separated point-like targets, whereas feature-level fusion outperforms it for extended targets by increasing point cloud cardinality, similar to a diversity gain. We use the Chamfer distance metric to jointly assess the accuracy and completeness of the reconstructed point clouds.
\end{itemize}

This paper is organized as follows. A survey of prior works on multi-band sensing is presented in Section~\ref{sec:related}. Section~\ref{sec:system} introduces the system and channel model. The sensing procedure is presented in Section~\ref{sec:sensing}, and the multi-band fusion strategies are discussed in Section~\ref{sec:fusion}. Simulation results are provided in Section~\ref{sec:results}, and Section~\ref{sec:conclusion} concludes the paper.

\section{Multi-Band Sensing: Related Works}
\label{sec:related}

In~\cite{gonzalez2025six}, multi-band sensing for ISAC is introduced as a promising technology, highlighting the advantages of increased frequency bandwidth together with hardware-induced challenges. %
The technical challenges brought by frequency band apertures are characterized in~\cite{wan2024ofdm}. 
The likelihood function of the multi-band signal model has sharper main-lobes, improving resolution, and frequent fluctuations caused by the frequency gap in the received signal. In~\cite{gonzalez2025six}, Non-coherent processing is proposed to address inter-band sensing issues while still exploiting the different propagation properties of each band. The authors in  ~\cite{liu2025ca} extend the concept of Carrier Aggregation (CA) for sensing in inter-band monostatic systems. After phase alignment, the high- and low-frequency echo signals are combined to compensate for the target’s frequency-dependent scattering response. 
In~\cite{pegoraro2024hisac} a system for coherent processing in inter-band monostatic and bistatic scenarios was developed. Phase misalignments between TX and RX and across multiple subbands are corrected using a reference path, and parameters are then estimated via compressed-sensing techniques.
The emerging Frequency Range~3 (FR3, 7--24\,GHz) band is of particular interest for multi-band ISAC in 6G~\cite{baduge2025fr3}. In~\cite{pegoraro2025fr3}, An experimental study shows that real targets have frequency-dependent (anisotropic) scattering over GHz-wide FR3 bands, invalidating the frequency-isotropic assumption commonly used in prior work. In~\cite{wang2026dmc}, multi-band sensing in FR3 with dense multipath is studied, showing that per-band processing followed by cross-band combination significantly improves estimation accuracy despite background interference.
Most existing work focuses on single-point targets and assumes known or identical interaction points across bands. This work instead studies multi-band fusion for extended targets, where interaction points may differ across bands and the optimal fusion approach depends on target type.

\section{System Model}
\label{sec:system}

We consider a bistatic MIMO-OFDM ISAC system over $L$ disjoint frequency sub-bands. The transmitter (TX) is a road-side unit (RSU) and the receiver (RX) is a base station (BS), with known positions $\vect{p}_{\mathrm{TX}}$ and $\vect{p}_{\mathrm{RX}}$, respectively.

\subsection{Multi-Band Signal Model}

In each sub-band $\ell \in \{1,\ldots,L\}$, the TX transmits an OFDM signal with carrier frequency $f_c^\ell$, subcarrier spacing $\Delta_f^\ell$, $N^\ell$ subcarriers, and $M^\ell$ OFDM symbols per frame. The bandwidth of sub-band $\ell$ is $B^\ell = N^\ell \Delta_f^\ell$. We define the set of pilot positions $\mathcal{S}_p^\ell \subseteq \{0,\ldots,N^\ell-1\} \times \{0,\ldots,M^\ell-1\}$ as the set of subcarrier-symbol index pairs $(n,m)$ that carry known pilot symbols. The transmitted baseband symbol on subcarrier $n$ and OFDM symbol $m$ in band $\ell$ is
\begin{equation}
    s^\ell[n,m] = \sqrt{P_{\mathrm{TX}}} \, a^\ell[n,m],
    \label{eq:tx_symbol}
\end{equation}
where $P_{\mathrm{TX}}$ is the transmit power and $a^\ell[n,m]$ is a unit-power communication symbol (e.g., QPSK). For $(n,m) \in \mathcal{S}_p^\ell$, the symbol $a^\ell[n,m]$ is a known pilot; otherwise it carries data.

\subsection{Propagation Model and Extended Target}

\begin{figure}[t]
    \centering
    \includegraphics[width=\columnwidth]{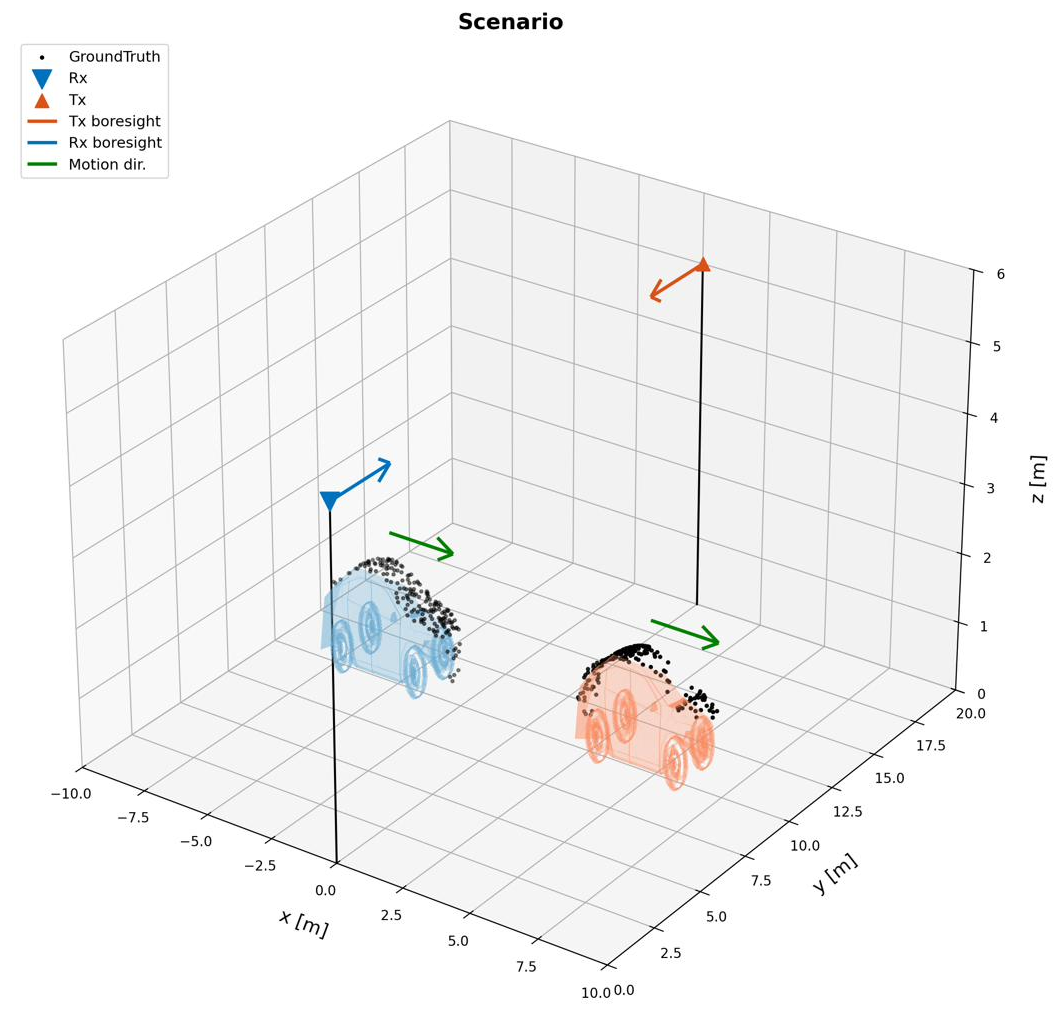}
    \caption{Simulation scenario showing the TX (RSU) and RX (BS) positions, the two target vehicles, and the ground truth interaction points generated by ray tracing.}
    \label{fig:scenario}
\end{figure}

We consider the bistatic sensing scenario in Fig.~\ref{fig:scenario}. In each sub-band $\ell$, the channel between TX, target, and RX has $K^\ell$ propagation paths, each associated with an interaction point on the target surface. The $k$-th interaction point in band $\ell$ is at $\vect{p}_k^\ell = (x_k^\ell, y_k^\ell, z_k^\ell)$, with direction of arrival (DoA) $(\theta_k^{r,\ell}, \phi_k^{r,\ell})$ at the RX and direction of departure (DoD) $(\theta_k^{t,\ell}, \phi_k^{t,\ell})$ at the TX. The bistatic delay of the $k$-th path is
\begin{equation}
    \tau_k^\ell = \frac{\|\vect{p}_k^\ell - \vect{p}_{\mathrm{TX}}\| + \|\vect{p}_k^\ell - \vect{p}_{\mathrm{RX}}\|}{c},
    \label{eq:delay}
\end{equation}
and the bistatic Doppler shift is
\begin{equation}
    f_{D,k}^\ell = \frac{f_c^\ell}{c} \left(\hat{\vect{d}}_{\mathrm{TX},k}^\ell + \hat{\vect{d}}_{\mathrm{RX},k}^\ell\right)\trans \vect{v}_k,
    \label{eq:doppler}
\end{equation}
where $\hat{\vect{d}}_{\mathrm{TX},k}^\ell$ and $\hat{\vect{d}}_{\mathrm{RX},k}^\ell$ are the unit vectors from TX and RX towards the $k$-th point, and $\vect{v}_k$ is its velocity.

\begin{figure}[t]
    \centering
    \includegraphics[width=\columnwidth]{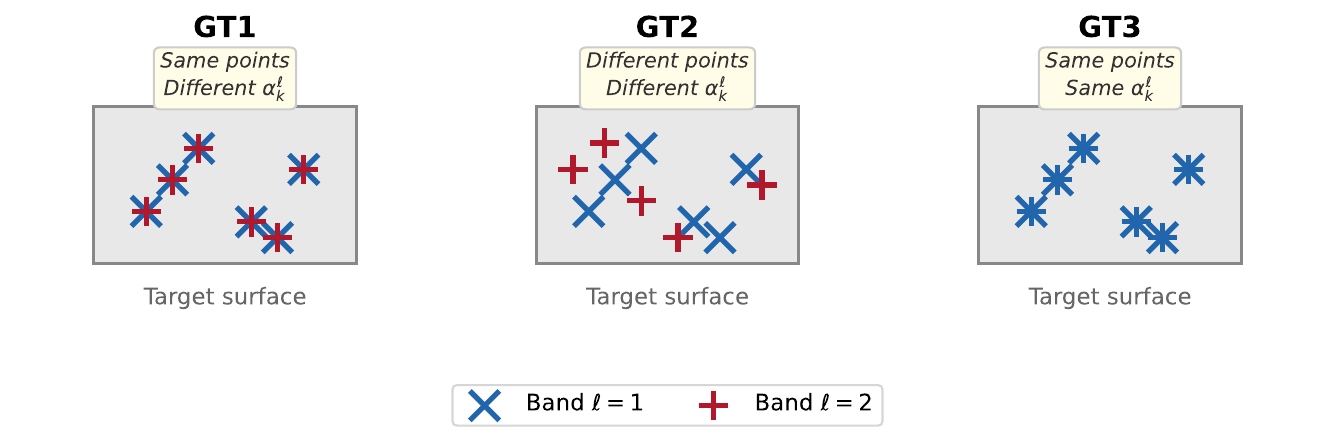}
    \caption{Illustration of the three ground truth models. Different colors indicate different channel coefficients.}
    \label{fig:gt_models}
\end{figure}

The channel parameters for each band are generated using Sionna ray tracer~\cite{sionna}, which provides for each path~$k$ in band~$\ell$, the complex channel coefficient $\alpha_k^\ell$, the bistatic delay~$\tau_k^\ell$, the AoA, AoD, and the path type. We restrict the analysis to single-bounce paths.
The number of interaction points $K^\ell$ and their locations may differ across bands, since different frequencies interact differently with the target surface. To capture different levels of cross-band consistency, we consider three ground truth (GT) models as shown in Fig.~\ref{fig:gt_models}:
\begin{itemize}
    \item \textbf{GT1}: same interaction point locations with different channel coefficients across bands. This can model an \emph{inter-band} scenario, where the same points are visible at all frequencies but their scattering response (amplitude and phase) varies with frequency.
    \item \textbf{GT2}: different locations of interaction points across bands with different channel coefficients. This captures the most general \emph{inter-band} case, where each frequency has its own interaction point on the object.
    \item \textbf{GT3}: same interaction-point locations and channel coefficients across bands. It can be applied in the \emph{intra-band} case, where bands are close enough in frequency to treat the channel as constant.
\end{itemize}

Which model best describes a given physical scenario depends on several factors like the frequency, frequency gap, object, etc. and is out the scope of the paper. We consider the different models here to gain insight of multi-band sensing for different possible multi-band setups and scenarios.

\subsection{Antenna Array Model}

Both TX and RX are equipped with uniform rectangular arrays (URAs). Without loss of generality, we assume that each sub-band $\ell$ is served by a dedicated co-located array at both the TX and RX side, with inter-element spacing $d^\ell = \lambda^\ell / 2$, where $\lambda^\ell = c/f_c^\ell$. The URA at node $q \in \{\mathrm{TX}, \mathrm{RX}\}$ has $N^q_{\mathrm{az}} \times N^q_{\mathrm{el}}$ elements. The steering vector at sub-band $\ell$ is
\begin{equation}
    \vect{a}_q^\ell(\theta,\phi) = e^{j \frac{2\pi}{\lambda^\ell} \vect{p}^{q,\ell}_{\mathrm{az}} \sin\theta \cos\phi} \otimes e^{j \frac{2\pi}{\lambda^\ell} \vect{p}^{q,\ell}_{\mathrm{el}} \sin\phi},
    \label{eq:steering}
\end{equation}
where $\vect{p}^{q,\ell}_{\mathrm{az}} = d^\ell[0,\ldots,N^q_{\mathrm{az}}-1]\trans$, $\vect{p}^{q,\ell}_{\mathrm{el}} = d^\ell[0,\ldots,N^q_{\mathrm{el}}-1]\trans$, and $\otimes$ denotes the Kronecker product.

\subsection{Received Signal Model}

The TX applies a beamforming vector $\vect{w}_{\mathrm{TX}}^\ell \in \C^{N_{\mathrm{az}}^{\mathrm{TX}} N_{\mathrm{el}}^{\mathrm{TX}} \times 1}$ in each band. The received signal in band $\ell$ at subcarrier $n$ and symbol $m$ is
\begin{align}
    \vect{y}^\ell[n,m] &= \sum_{k=1}^{K^\ell} \alpha_k^\ell \, e^{-j2\pi (f_c^\ell + n\Delta_f^\ell) \tau_k^\ell} \, e^{j2\pi m T_s^\ell f_{D,k}^\ell} \notag \\
    &\quad \times \vect{a}_{\mathrm{RX}}^\ell(\theta_k^{r,\ell}, \phi_k^{r,\ell}) \, \vect{a}_{\mathrm{TX}}^\ell(\theta_k^{t,\ell}, \phi_k^{t,\ell})\herm \vect{w}_{\mathrm{TX}}^\ell \, s^\ell[n,m] \notag \\
    &\quad + \vect{n}^\ell[n,m],
    \label{eq:rx_signal}
\end{align}
where $\alpha_k^\ell$ is the complex coefficient of the $k$-th interaction point in band $\ell$, $T_s^\ell$ is the OFDM symbol duration, and $\vect{n}^\ell[n,m] \sim \mathcal{CN}(\vect{0}, \sigma_n^2 \mat{I})$ is additive white Gaussian noise. In a bistatic configuration, independent oscillators at TX and RX cause synchronization impairments such as timing offset (TO) and carrier frequency offset (CFO)~\cite{gonzalez2025six}. These can be compensated using a known reference path, e.g., the LoS link. In this work, we assume perfect synchronization and time alignment across all frequency bands at both TX and RX, i.e., all bands share a common timing reference. The impact of residual errors on multi-band sensing is left for future work.

\section{Sensing Procedure}
\label{sec:sensing}

\begin{figure}[t]
    \centering
    \includegraphics[width=\columnwidth,trim=26 44 62 8,clip]{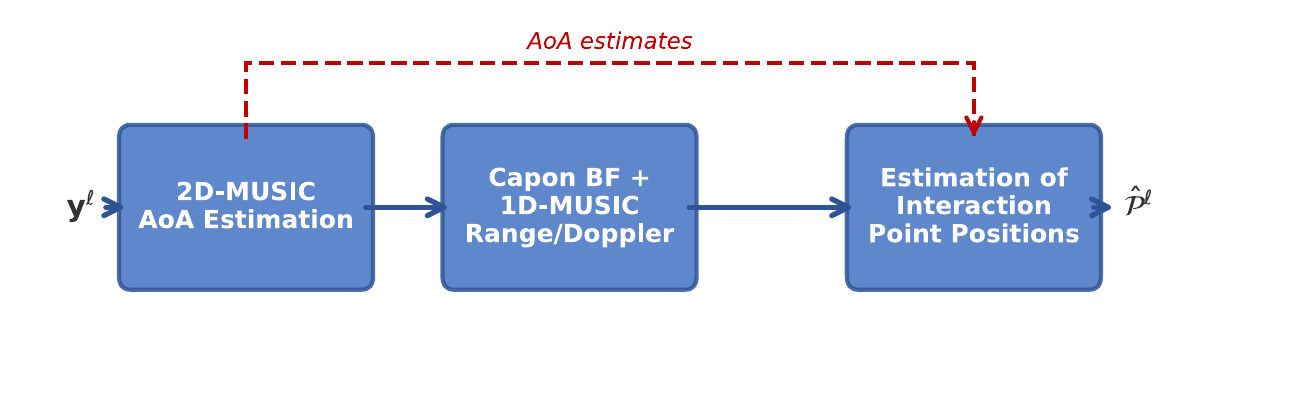}
    \caption{Block diagram of the per-band sensing procedure.}
    \label{fig:pipeline}
\end{figure}

The sensing procedure runs independently in each sub-band $\ell$ and comprises three stages (Fig.~\ref{fig:pipeline}): AoA estimation, per-path beamforming with delay/Doppler estimation, and interaction point position estimation. Angular estimation is performed first because (i) the spatial correlation matrix exploits the full received signal (pilot and data), maximizing available samples, and (ii) the subsequent delay/Doppler estimation benefits from the beamforming gain after AoAs are estimated. The TX illuminates the target area by steering a beam towards the sensing direction $(\theta_s, \phi_s)$, assumed to be known \emph{a priori}. %
The TX beamforming vector in band $\ell$ is $\vect{w}_{\mathrm{TX}}^\ell = \vect{a}_{\mathrm{TX}}^\ell(\theta_s, \phi_s)$, normalized such that $\|\vect{w}_{\mathrm{TX}}^\ell\|^2 = 1$.

\subsection{AoA Estimation via 2D-MUSIC}

At the RX, the AoAs of the impinging signals are estimated using the 2D-MUSIC algorithm. The spatial correlation matrix of the received signal is estimated as
\begin{equation}
    \hat{\mat{R}}_y^\ell = \frac{1}{N^\ell M^\ell} \sum_{n,m} \vect{y}^\ell[n,m] \, \vect{y}^\ell[n,m]\herm,
    \label{eq:corr_matrix}
\end{equation}
where the sum runs over all subcarrier-symbol pairs (pilot and data) to exploit the full signal for the angular estimation. The eigendecomposition of $\hat{\mat{R}}_y^\ell$ separates the signal and noise subspaces. The number of impinging signals $\hat{K}^\ell$ (model order) is estimated using the Minimum Description Length (MDL). In general, $\hat{K}^\ell \leq K^\ell$, as some interaction points may not be resolvable due to limited angular resolution or low SNR. The noise subspace $\mat{U}_n^\ell$ is then formed from the $N_{\mathrm{az}}^{\mathrm{RX}} N_{\mathrm{el}}^{\mathrm{RX}} - \hat{K}^\ell$ eigenvectors associated with the smallest eigenvalues. The 2D-MUSIC pseudo-spectrum is computed as
\begin{equation}
    P_{\mathrm{MUSIC}}^\ell(\theta,\phi) = \frac{1}{\vect{a}_{\mathrm{RX}}^\ell(\theta,\phi)\herm \mat{U}_n^\ell {\mat{U}_n^\ell}\herm \vect{a}_{\mathrm{RX}}^\ell(\theta,\phi)},
    \label{eq:music_aoa}
\end{equation}
and the $\hat{K}^\ell$ dominant peaks yield the estimated AoAs $\{(\hat{\theta}_i^\ell, \hat{\phi}_i^\ell)\}_{i=1}^{\hat{K}^\ell}$.

\subsection{Capon Beamforming for Path Isolation}

For each estimated AoA $(\hat{\theta}_i^\ell, \hat{\phi}_i^\ell)$, a Capon (MVDR) beamformer is applied on the RX signal to isolate the signal component from that direction while suppressing interference from other paths:
\begin{equation}
    \vect{w}_{\mathrm{RX},i}^\ell = \frac{(\hat{\mat{R}}_y^\ell)^{-1} \vect{a}_{\mathrm{RX}}^\ell(\hat{\theta}_i^\ell, \hat{\phi}_i^\ell)}{\vect{a}_{\mathrm{RX}}^\ell(\hat{\theta}_i^\ell, \hat{\phi}_i^\ell)\herm (\hat{\mat{R}}_y^\ell)^{-1} \vect{a}_{\mathrm{RX}}^\ell(\hat{\theta}_i^\ell, \hat{\phi}_i^\ell)}.
    \label{eq:capon}
\end{equation}
The beamformed signal for the $i$-th path on the pilot positions is
\begin{equation}
    z_i^\ell[n_p, m_p] = {\vect{w}_{\mathrm{RX},i}^\ell}\herm \vect{y}^\ell[n_p, m_p], \quad (n_p, m_p) \in \mathcal{S}_p^\ell,
    \label{eq:bf_signal}
\end{equation}
After least-squares equalization (dividing by the known pilot symbols), the resulting signal ideally contains the phase information from the $i$-th interaction point across the pilot subcarriers and symbols. Since delay and Doppler are estimated from a subsampled pilot grid (every $N_s$ subcarriers in frequency and every $M_s$ symbols in time), standard aliasing constraints apply: the maximum unambiguous bistatic range is $R_{\max} = c/(N_s\Delta_f)$, and the maximum unambiguous Doppler is $f_{D,\max} = 1/(2M_sT_s^\ell)$. The sensing parameters are selected so that both constraints are satisfied.

\subsection{Range and Doppler Estimation via MUSIC}

For each isolated path $i$, delay and Doppler are estimated sequentially with 1D-MUSIC. After Capon beamforming and least-squares equalization, $z_i^\ell[n_p, m_p]$ ideally contains a single complex sinusoid whose subcarrier frequency corresponds to the delay $\tau_i$. A correlation matrix over pilot subcarriers is formed, and the 1D-MUSIC delay pseudo-spectrum yields $\hat{\tau}_i^\ell$. The Doppler shift $\hat{f}_{D,i}^\ell$ is obtained analogously by applying 1D-MUSIC in time. We assume that for each estimated direction $(\hat{\theta}_i^\ell, \hat{\phi}_i^\ell)$ there is at most one interaction point, i.e., a single delay and Doppler estimate per AoA. Each estimated path $i$ in band $\ell$ is thus characterized by $(\hat{\theta}_i^\ell, \hat{\phi}_i^\ell, \hat{\tau}_i^\ell, \hat{f}_{D,i}^\ell)$.

\subsection{Estimation of Interaction Point Positions}

The 3D position of the $i$-th interaction point is obtained by combining the estimated AoA and bistatic delay with the known TX and RX positions, following the bistatic geometry in~\cite{pucci2022performance}. Let $\hat{\vect{\mu}}_{\mathrm{RX},i}^\ell$ be the unit vector from the RX to the $i$-th point. The bistatic range is $\hat{R}_i^\ell = c\hat{\tau}_i^\ell$. The RX-to-target distance is~\cite{pucci2022performance}
\begin{equation}
    \hat{R}_{\mathrm{RX},i}^\ell = \frac{(\hat{R}_i^\ell)^2 - \|\vect{p}_{\mathrm{TX}} - \vect{p}_{\mathrm{RX}}\|^2}{2\bigl(\hat{R}_i^\ell - \|\vect{p}_{\mathrm{TX}} - \vect{p}_{\mathrm{RX}}\|\,(\hat{\vect{\mu}}_{\mathrm{RX},i}^\ell \cdot \hat{\vect{\mu}}_{\mathrm{RX},i}^{\mathrm{TX},\ell})\bigr)},
    \label{eq:Rrx}
\end{equation}
where $\hat{\vect{\mu}}_{\mathrm{RX},i}^{\mathrm{TX},\ell}$ is the unit vector from RX to TX. The estimated 3D position is
\begin{equation}
    \hat{\vect{p}}_i^\ell = \vect{p}_{\mathrm{RX}} + \hat{\vect{\mu}}_{\mathrm{RX},i}^\ell \, \hat{R}_{\mathrm{RX},i}^\ell.
    \label{eq:localization}
\end{equation}
The velocity is obtained from the Doppler estimate via~\eqref{eq:doppler}. The resulting estimates form the per-band point cloud $\hat{\mathcal{P}}^\ell = \{\hat{\vect{p}}_i^\ell\}_{i=1}^{\hat{K}^\ell}$.

\section{Multi-Band Fusion Strategies}
\label{sec:fusion}

After estimating the per-band point clouds $\hat{\mathcal{P}}^1, \ldots, \hat{\mathcal{P}}^L$, the challenge is how best to combine them. We consider here two strategies, suited to different use cases.

\subsection{Strategy 1: Data Association with Non-Coherent Fusion}

This strategy aims to identify pairs of estimated points across bands that likely originate from the same physical interaction point, and then refine the parameter estimate by combining measurements.

\subsubsection{Association}
For each pair of distinct bands $(\ell, \ell')$ and each point $\hat{\vect{p}}_i^\ell \in \hat{\mathcal{P}}^\ell$, we search for the nearest pair of points across the two bands which are most within an Euclidean distance of $\varepsilon$
\begin{equation}
    \| \hat{\vect{p}}_i^\ell - \hat{\vect{p}}_j^{\ell'} \| \leq \varepsilon,
    \label{eq:association}
\end{equation}
Associations are pairwise: once a point is matched, it is removed from the candidate set.

\subsubsection{Non-coherent fusion}
For each group of associated points across bands, the beamformed signals are combined by concatenating the pilot-domain observations from all matched bands, forming an extended measurement vector for MUSIC-based delay (and Doppler) estimation with more samples. Because the bands may have different phase offsets, coherent (phase-aligned) fusion is not possible, so the algorithm uses non-coherent combination. The fused point cloud $\hat{\mathcal{P}}_{\mathrm{assoc}}$ then includes (i)~re-estimated parameters for associated pairs and (ii)~the unmatched points from each band, retained with their single-band parameter estimates.

\subsubsection{Role of the threshold $\varepsilon$}
The threshold controls a key trade-off. A small $\varepsilon$ prevents false associations but may miss points that genuinely correspond to the same interaction point. A large $\varepsilon$ pairs more points but can wrongly link points from different ground-truth targets, degrading the fused estimate.

\subsection{Strategy 2: Feature-Level Fusion (Point Cloud Union)}

This strategy bypasses the association step entirely and simply takes the union of the per-band point clouds:
\begin{equation}
    \hat{\mathcal{P}}_{\mathrm{union}} = \hat{\mathcal{P}}^1 \cup \hat{\mathcal{P}}^2 \cup \cdots \cup \hat{\mathcal{P}}^L.
    \label{eq:union}
\end{equation}
No attempt is made to pair or refine individual estimates. This strategy corresponds to the special case $\varepsilon = 0$ in the data association framework. As each band may detect a different subset of interaction points due to frequency-dependent scattering (e.g., under GT2), their union increases the cardinality of the estimated point cloud. This resembles a diversity gain: each band provides an independent observation of the target, and combining them yields a more complete reconstruction.

\section{Simulation Results}
\label{sec:results}

\subsection{Simulation Setup}

The simulation scenario consists of a $20 \times 20$\,m outdoor area. The TX (RSU) is equipped with a 4x4 URA and located at $(0, 20, 5)$\,m and the RX (BS) has a 8x8 URA and is located at $(0, 0, 5)$\,m, facing each other, similarly as considered in current 6G evaluations at 3GPP~\cite{3gpp_6g_eval}. %
For simplicity, we consider a static scenario where all targets are stationary. The Doppler estimation stage described in Section~\ref{sec:sensing} is retained for generality and will be evaluated in future work.

For the single-point target case, $K^\ell$ scatterers are placed at random locations within the scenario area, with channel parameters generated independently for each band by Sionna. For the extended target case, interaction points are generated by running Sionna ray tracing on the 3D vehicle models imported via Blender; two vehicles are placed in a row and the $K^\ell$ paths with the largest channel coefficient magnitudes (strongest paths) are selected per band. The scenario geometry and ground-truth point clouds are illustrated in Fig.~\ref{fig:scenario}.

The OFDM waveform follows 5G NR numerology $\mu = 1$ with a subcarrier spacing of $\Delta_f = 30$\,kHz. The system operates over $L = 2$ bands with starting frequencies $f_c^1 = 6.7$\,GHz and $f_c^2 = 7.7$\,GHz, each with a bandwidth of $B = 122$\,MHz. Each band carries $N = 4096$ subcarriers, of which $N_p = 256$ are uniformly spaced pilot subcarriers (one every 16 in the subcarrier domain). A total of $M = 56$ OFDM symbols are transmitted per beam direction (corresponding to 4 NR slots), of which $M_p = 14$ carry pilot symbols (one every 4 in the symbol domain). The SNR at the receiver is defined as
\begin{equation}
    \mathrm{SNR} = \frac{P_{\mathrm{RX}}}{\sigma_n^2},
    \label{eq:snr}
\end{equation}
where $P_{\mathrm{RX}}$ is the received signal power, computed from the channel parameters for each Monte Carlo realization, and $\sigma_n^2$ is the noise power, set accordingly for each target SNR value. The TX power is $P_{\mathrm{TX}} = 23$\,dBm. All results are averaged over 500 Monte Carlo runs. Table~\ref{tab:params} lists the main parameters.

\begin{table}[t]
    \centering
    \caption{Simulation Parameters}
    \label{tab:params}
    \begin{tabular}{l c}
        \toprule
        \textbf{Parameter} & \textbf{Value} \\
        \midrule
        Carrier frequencies $f_c^1, f_c^2$ & 6.7, 7.7 GHz \\
        Bandwidth $B$ (per band) & 122 MHz \\
        Subcarrier spacing $\Delta_f$ & 30 kHz \\
        Total subcarriers $N$ & 4096 \\
        Pilot subcarriers $N_p$ & 256 (1 every 16) \\
        OFDM symbols $M$ & 56 (4 slots) \\
        Pilot symbols $M_p$ & 14 (1 every 4) \\
        \midrule
        TX (RSU) position & $(0, 20, 5)$ m \\
        RX (BS) position & $(0, 0, 5)$ m \\
        RX (BS) array size & $8 \times 8$ URA \\
        TX (RSU) array size & $4 \times 4$ URA \\
        Antenna spacing (per band) & $\lambda^\ell/2$ \\
        \bottomrule
    \end{tabular}
\end{table}

\subsection{Performance Metric: Chamfer Distance}

The sensing performance is evaluated using the Chamfer distance~\cite{pegoraro2025fr3} between the estimated point cloud $\hat{\mathcal{P}}$ and the ground-truth point cloud $\mathcal{P}_{\mathrm{GT}}$. The Chamfer distance is computed solely on the 3D Cartesian coordinates $(x, y, z)$ of the interaction points, i.e., velocity information is not considered. It is defined as
\begin{equation}
    d_{\mathrm{CD}}(\hat{\mathcal{P}}, \mathcal{P}_{\mathrm{GT}}) = d_{\mathrm{FW}}(\hat{\mathcal{P}}, \mathcal{P}_{\mathrm{GT}}) + d_{\mathrm{BW}}(\hat{\mathcal{P}}, \mathcal{P}_{\mathrm{GT}}),
    \label{eq:chamfer}
\end{equation}
where the \emph{forward error}
\begin{equation}
    d_{\mathrm{FW}}(\hat{\mathcal{P}}, \mathcal{P}_{\mathrm{GT}}) = \frac{1}{|\hat{\mathcal{P}}|} \sum_{\hat{\vect{p}} \in \hat{\mathcal{P}}} \min_{\vect{p} \in \mathcal{P}_{\mathrm{GT}}} \|\hat{\vect{p}} - \vect{p}\|^2
    \label{eq:forward}
\end{equation}
measures the \emph{accuracy} of the estimated points (how close each estimate is to its nearest ground truth), and the \emph{backward error}
\begin{equation}
    d_{\mathrm{BW}}(\hat{\mathcal{P}}, \mathcal{P}_{\mathrm{GT}}) = \frac{1}{|\mathcal{P}_{\mathrm{GT}}|} \sum_{\vect{p} \in \mathcal{P}_{\mathrm{GT}}} \min_{\hat{\vect{p}} \in \hat{\mathcal{P}}} \|\vect{p} - \hat{\vect{p}}\|^2
    \label{eq:backward}
\end{equation}
measures the \emph{completeness} of the estimated point cloud (how well the ground truth is covered). For a single-point target, the forward error reduces to the squared RMSE. 

\subsection{Results: Point-Like Targets}

\begin{figure}[t]
    \centering
    \includegraphics[width=\columnwidth]{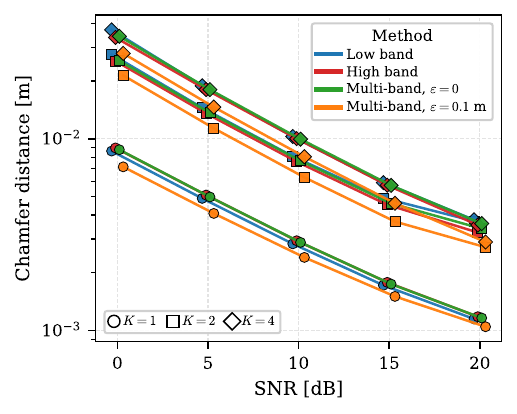}
    \caption{Chamfer distance vs.\ SNR for multiple $K^\ell \in \{1, 2, 4\}$ single-point target under GT1. Multi-band fusion with $\varepsilon = 0.1$\,m consistently outperforms the single-band baselines.}
    \label{fig:single_point}
\end{figure}

Fig.~\ref{fig:single_point} shows the Chamfer distance versus SNR for one or multiple $K^\ell \in \{1, 2, 4\}$ single-point targets under GT1. In this regime, the data association strategy with threshold $\varepsilon = 0.1$\,m correctly pairs the estimates from the two bands, and non-coherent measurement fusion consistently improves accuracy over single-band baselines for all $K^\ell$. Feature-level fusion ($\varepsilon = 0$) provides no accuracy gain in this case, as combining two independent estimates of the same point without re-estimation does not reduce the forward error.

\subsection{Results: Extended Targets}

\begin{figure}[t]
    \centering
    \includegraphics[width=\columnwidth]{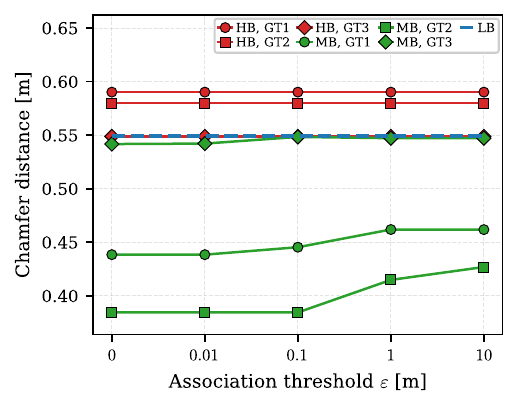}
    \caption{Chamfer distance vs.\ association threshold $\varepsilon$ for an extended target ($K^\ell = 350$, $\mathrm{SNR} = 20$\,dB) under GT1, GT2, and GT3. LB: low band; HB: high band; MB: multi-band fusion. Feature-level fusion ($\varepsilon = 0$) consistently achieves the lowest Chamfer distance for all GT models.}
    \label{fig:extended}
\end{figure}

Fig.~\ref{fig:extended} shows the Chamfer distance versus association threshold $\varepsilon$ for an extended target with $K^\ell = 350$ interaction points at $\mathrm{SNR} = 20$\,dB, evaluated under all three GT models. The LB channel is identical across all GT models and thus fixed, as seen from the coinciding LB curves in Fig.~\ref{fig:extended}. The HB channel differs per model: in GT1, it uses the same interaction point locations as LB but independent complex coefficients; in GT2, both locations and coefficients are drawn independently of LB; in GT3, the HB channel is an exact copy of LB. Since the Chamfer distance depends only on point locations, the evaluation reference changes with the GT model. In GT1 and GT3, LB and HB share the same point locations, so the per-band ground truths are identical. In GT2, the two bands have different point locations with potentially different cardinalities; for the multi-band case, the ground truth is taken as the union of the two per-band ground truths, yielding higher cardinality. Consequently, curves for different GT models use different reference ground truths and are not directly comparable.

For small $\varepsilon$ (including $\varepsilon = 0$, i.e., feature-level fusion), the multi-band strategies achieve the lowest Chamfer distance for each GT model, outperforming single-band baselines. As $\varepsilon$ increases, data association begins pairing points across bands; however, since the interaction points are closely spaced, many associations are incorrect and the fused estimate degrades. Under GT1, feature-level fusion helps because the same points are visible in both bands, maximizing the cardinality gain. Under GT2, the bands illuminate different point subsets, so the union cardinality is highest, yielding the largest completeness gain. GT3 behaves similarly to GT1. In all cases, feature-level fusion ($\varepsilon = 0$) is optimal for extended targets.

\subsection{Discussion: When to Use Which Strategy}

The choice between data association and feature-level fusion depends on the target structure:
\begin{itemize}
    \item \textbf{Point-like targets} (single or few well-separated interaction points): Data association is preferred since points are easily resolved in each band and hence the association is typically correct. Non-coherent fusion of measurements then improves estimation accuracy (lower forward error).
    \item \textbf{Extended targets} (many closely spaced interaction points): Feature-level fusion is preferred. Association is unreliable because (i)~each band detects only a subset of the closely spaced points, (ii)~the detected subsets may not overlap across bands, and (iii)~incorrectly associated points do not benefit from fusion. The sensing procedure is agnostic to the underlying GT model (GT1, GT2, or GT3), yet feature-level fusion consistently achieves the best performance across all three models. The Chamfer distance is also sensitive to point cloud cardinality: the backward error decreases when more ground-truth points have a nearby estimate, which is achieved by increasing the number of estimated points via union.
\end{itemize}
In practice, the target type can often be inferred from the use case: object detection (single-point) versus object reconstruction (extended target).

\section{Conclusion}
\label{sec:conclusion}

We studied non-coherent multi-band fusion for extended target sensing in a bistatic MIMO-OFDM ISAC system using three ground-truth models with varying cross-band channel consistency. We compared data association--based non-coherent fusion with feature-level fusion (point cloud union). For point-like targets under GT1, data association consistently improves accuracy by combining measurements across bands. For extended targets with closely spaced points, feature-level fusion performs better in all models by exploiting frequency-diversity-induced cardinality gains, analogous to spatial diversity. Thus, practical multi-band ISAC systems should adaptively select the fusion strategy based on the sensing task (e.g., object detection vs.\ reconstruction) rather than relying on a single approach. Future work will study multistatic setups with multiple TX--RX links, synchronization impairments and residual offset errors, and coherent fusion for point-like targets.

\balance
\bibliographystyle{IEEEtran}

\end{document}